\documentclass[11pt,letterpaper]{article}

\usepackage[margin=0.84in]{geometry}
\usepackage[T1]{fontenc}
\usepackage{lmodern}
\usepackage{microtype}
\usepackage{amsmath}
\usepackage{booktabs}
\usepackage{graphicx}
\usepackage{needspace}
\usepackage[authoryear,round]{natbib}
\setcitestyle{citesep={,}}
\usepackage{xcolor}
\definecolor{linkblue}{HTML}{214E70}
\definecolor{diagramfill}{HTML}{EFF4F8}
\definecolor{diagramedge}{HTML}{9DB2C3}
\definecolor{codebackground}{HTML}{F0F2F4}
\usepackage[colorlinks,allcolors=linkblue]{hyperref}
\hypersetup{
  pdftitle={EmojiCorpusAnalyzer (ECA): An Index and Retrieval Workbench for Emoji in Chinese Social-Media Corpora},
  pdfauthor={Chuyue Zheng, Xiaodong Yang, Bingkun Yu},
  pdfsubject={Information retrieval, corpus indexing, emoji},
  pdfkeywords={information retrieval, corpus indexing, emoji, concordance, social media, Weibo, RedNote}
}
\DeclareRobustCommand{\Software}[1]{\textsf{#1}}
\DeclareRobustCommand{\UI}[1]{\emph{#1}}
\DeclareRobustCommand{\Code}[1]{%
  \begingroup
  \setlength{\fboxsep}{1.25pt}%
  \colorbox{codebackground}{\texttt{#1}}%
  \endgroup
}
\DeclareRobustCommand{\SparklesGlyph}{%
  \raisebox{-0.13em}{\includegraphics[height=1em]{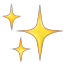}}}
\newcommand{\Panel}[2]{\fcolorbox{diagramedge}{diagramfill}{%
  \parbox[t][4.6\baselineskip][t]{0.185\linewidth}{%
    \raggedright\small\textbf{#1}\par\smallskip#2}}}
\newcommand{\CorpusScope}{5,000}
\newcommand{\CorpusEmojiTexts}{3,439}
\newcommand{\CorpusOccurrences}{26,265}
\newcommand{\ProbeCode}{U+2728}
\newcommand{\MatchedRows}{  0 & 1,561 & 1,561 \\
  1 & 472 & 472 \\
  2--4 & 881 & 881 \\
  5+ & 2,086 & 2,086 \\}
\newcommand{\InventoryRows}{  Weibo & Platform-native & 17,577 & 3,095 & 61.9 & 230 \\
  Weibo & Unicode & 8,688 & 1,422 & 28.4 & 775 \\
  RedNote & Platform-native & 3,673 & 1,250 & 25.0 & 37 \\
  RedNote & Unicode & 22,592 & 2,953 & 59.1 & 1,230 \\}
\newcommand{\WalkthroughRows}{  Weibo & 5,000 & 766 & 264 & 766 & 2,108 & 2,537 \\
  RedNote & 5,000 & 527 & 245 & 527 & 679 & 1,399 \\}

\title{\textbf{EmojiCorpusAnalyzer (ECA): An Index and Retrieval\\
Workbench for Emoji in Chinese Social-Media Corpora}}
\author{Chuyue Zheng, Xiaodong Yang, Bingkun Yu\\
Zhejiang University of Technology\\
\small Corresponding author: Xiaodong Yang (\href{mailto:xdyang@zjut.edu.cn}{\nolinkurl{xdyang@zjut.edu.cn}})}

\date{December 2026}

\begin{document}
\maketitle

\begin{abstract}
EmojiCorpusAnalyzer (ECA) is a local workbench for indexing and retrieving Unicode and platform-native emoji in Chinese social-media corpora. ECA indexes each detected form by its exact surface string, class, and code-point span in the display text. The walkthrough uses two cleaned and masked demonstration corpora of 5,000 Weibo posts and 5,000 RedNote notes. The texts are paired on their counts of formal emoji, which include recognized Unicode sequences and profile-declared platform-native labels. Each corpus contains 3,439 texts with at least one formal emoji and 26,265 formal emoji occurrences. An exact-form query for U+2728 (SPARKLES) returns 766 occurrences in 264 Weibo texts and 527 in 245 RedNote texts. Matching-text counts agree across frequency and concordance, and the collocation anchors preserve the indexed spans. The verification scripts reproduce these checks with the documented corpora, profiles, and query settings.

\end{abstract}


\section{Introduction}

Chinese social-media texts contain Unicode emoji sequences and
platform-native emoji encoded as bracketed labels. An analyst may
want to count the texts that contain a given form, count every
occurrence of that form, or inspect its lexical context. In the Weibo
demonstration corpus used here, \Code{\ProbeCode} (\SparklesGlyph{})
occurs 766 times in 264 texts. Keeping these units distinct makes
it possible to follow a frequency count back to the relevant text
and to locate the occurrences that anchor a lexical window.

\Software{EmojiCorpusAnalyzer} (ECA) indexes the exact surface
string, class, and code-point span of each detected form in the
display text. The index supports faceted Boolean filtering, exact-form
retrieval, keyword-in-context (KWIC) concordance, frequency summaries,
operational placement counts, and directional collocation windows.
A platform profile specifies the native labels and can supply images
for their display. The same importer serves Weibo and RedNote and
can take other corpora prepared in the common record format.

We describe how ECA links normalized records to the three retrieval
units of texts, occurrences, and token windows. On two count-matched
demonstration corpora, we verify that frequency and concordance give
the same matching-text counts for an exact form and that the
collocation windows use the corresponding indexed anchors.

\Needspace{7\baselineskip}
\section{Related research and systems}

Studies of Weibo examine how emoji sequences and their placement
contribute to pragmatic interpretation \citep{geHerring2018,yangLiu2021}.
Work on BiliBili examines how graphicons are distributed across comments
and replies and how they interact with sentence-final particles
\citep{zhangBilibili2022,zhangSfp2023}. An operational position count
helps locate candidate contexts for interactional analysis. Interpretation
depends on the text and its discourse setting.

General corpus query systems such as \Software{CQPweb} provide
concordance and collocation over annotated texts \citep{hardie2012}.
\Software{EmojiCloud} summarizes emoji frequency and prominence
\citep{feng2022}. Computational work has also explored joint
representations of words and emoji \citep{zhangEmojiGraph2024}.
ECA connects corpus-level counts and lexical windows to the spans
of Unicode and platform-native emoji in imported social-media texts.

ECA uses a stand-off index, with occurrence spans pointing into
separately stored texts \citep{ideSuderman2007}. The Unicode emoji
and text-segmentation specifications distinguish emoji sequences,
individual code points, and grapheme boundaries
\citep{unicodeEmoji,unicodeSegmentation}. Text-processing pipelines
can handle emoji differently \citep{shoeb2021}. ECA preserves the
matched surface string so that the indexed form can be checked against
the stored text.

\section{Retrieval task and index}

\subsection{Paired demonstration corpora}

The Weibo demonstration corpus uses the prepared post body
(\Code{content\_display}), and the RedNote corpus uses the note
description (\Code{desc}). Each corpus contains \CorpusScope{}
nonblank normalized records. Each record has a local identifier,
the role \Code{post}, and display text. Both sources underwent
the same cleaning and masking procedure, which masks detected
contact details, account mentions, and URLs.

We count recognized Unicode emoji sequences and profile-declared
platform-native labels as \emph{formal emoji}. Other bracketed
strings can be indexed as unverified candidates. Records are
paired on the number of formal emoji occurrences per text. The
pairing procedure takes eligible RedNote descriptions in source
row order and matches each to the next available Weibo post with the
same count, ordered by its local text key. The resulting
\CorpusScope{} pairs have identical count sequences
(Table~\ref{tab:matched}). Each corpus contains \CorpusEmojiTexts{}
texts with at least one formal emoji and \CorpusOccurrences{}
formal emoji occurrences.

\begin{table}[!htbp]
  \centering
  \small
  \caption{Shared distribution of formal emoji occurrences per text in the two demonstration corpora}
  \label{tab:matched}
  \begin{tabular}{lrr}
    \toprule
    Formal emoji occurrences per text & Weibo texts & RedNote texts \\
    \midrule
    \MatchedRows
    \bottomrule
  \end{tabular}
\end{table}

\subsection{Corpus ingestion and form identity}

\begin{figure}[!htbp]
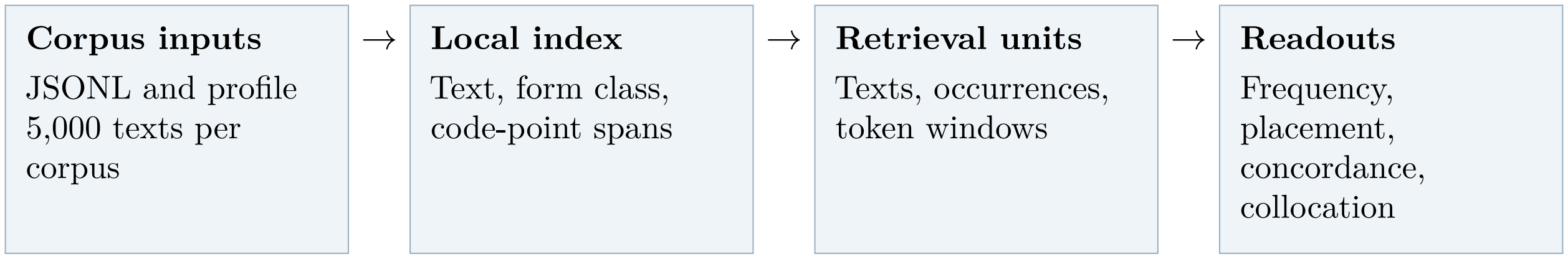

  \centering
  \setlength{\fboxsep}{6pt}
  \Panel{Corpus inputs}{JSONL and profile\\\CorpusScope{} texts per corpus}
  \(\rightarrow\)
  \Panel{Local index}{Text, form class, code-point spans}
  \(\rightarrow\)
  \Panel{Retrieval units}{Texts, occurrences, token windows}
  \(\rightarrow\)
  \Panel{Readouts}{Frequency, placement, concordance, collocation}
  \caption{ECA ingestion, indexing, and retrieval workflow for the demonstration corpora}
  \label{fig:pipeline}
\end{figure}

In \UI{Corpus Manager}, the \UI{Import a corpus} workflow takes a
normalized CSV or JSONL file and a JSON platform profile. This
walkthrough uses JSONL (Figure~\ref{fig:pipeline}). The Weibo
profile lists platform-native labels in the prepared corpus. The
RedNote profile lists bracketed labels identified through the
uppercase-\Code{R} convention in the source export. Both corpora
use the same Unicode sequence matcher.

An indexed form is identified by its exact surface string and class.
Each occurrence has a zero-based, half-open span \([a,b)\) measured
in Unicode code points of the stored display text. Class definitions
and declarations in the platform profile determine which forms the
system counts as formal emoji. Concordance also has a filter for
unverified bracketed candidates.

The common format can represent metadata and reply links when the
source provides them. Native RedNote CSV and paired JSONL exports
can be converted to that format. The application also opens
compatible indexes in read-only mode. The walkthrough uses the
normalized post bodies and note descriptions.

\subsection{Query semantics and retrieval units}

The selected corpus and text roles define the scope \(S\) in this
walkthrough. Concordance combines filters across groups with
\textsc{and} and combines alternatives within a multi-select group
with \textsc{or}. Form, class, and position predicates apply to
the same occurrence when used together. Text-level filters can
further restrict the records returned by the query.

Let \(O_e(t)\) denote the set of indexed spans of form \(e\) in text
\(t\), with both the surface string and class fixed. Over \(S\), the
frequency view reports the occurrence count \(F(e,S)\) and the
matching-text count \(T(e,S)\).
\[
  F(e,S) = \sum_{t\in S} |O_e(t)|,
  \qquad
  T(e,S) = \sum_{t\in S} \mathbf{1}\bigl[|O_e(t)| > 0\bigr].
\]
An exact-form concordance query for \(e\) over the same scope
returns \(T(e,S)\) matching texts. For nonempty \(S\), text
coverage of \(e\) is \(T(e,S)/|S|\).

The concordance can show a full matched text or a KWIC line around
a literal string match in that text. The positional and collocation
views use indexed spans. Collocation centres a token window on each
target occurrence. The interface displays a platform-native image
alongside its bracketed label when the profile supplies a readable
image mapping.

\section{Demonstration results}

\subsection{Occurrences and coverage}

\begin{figure}[!htbp]
  \centering
  \includegraphics[width=\linewidth]{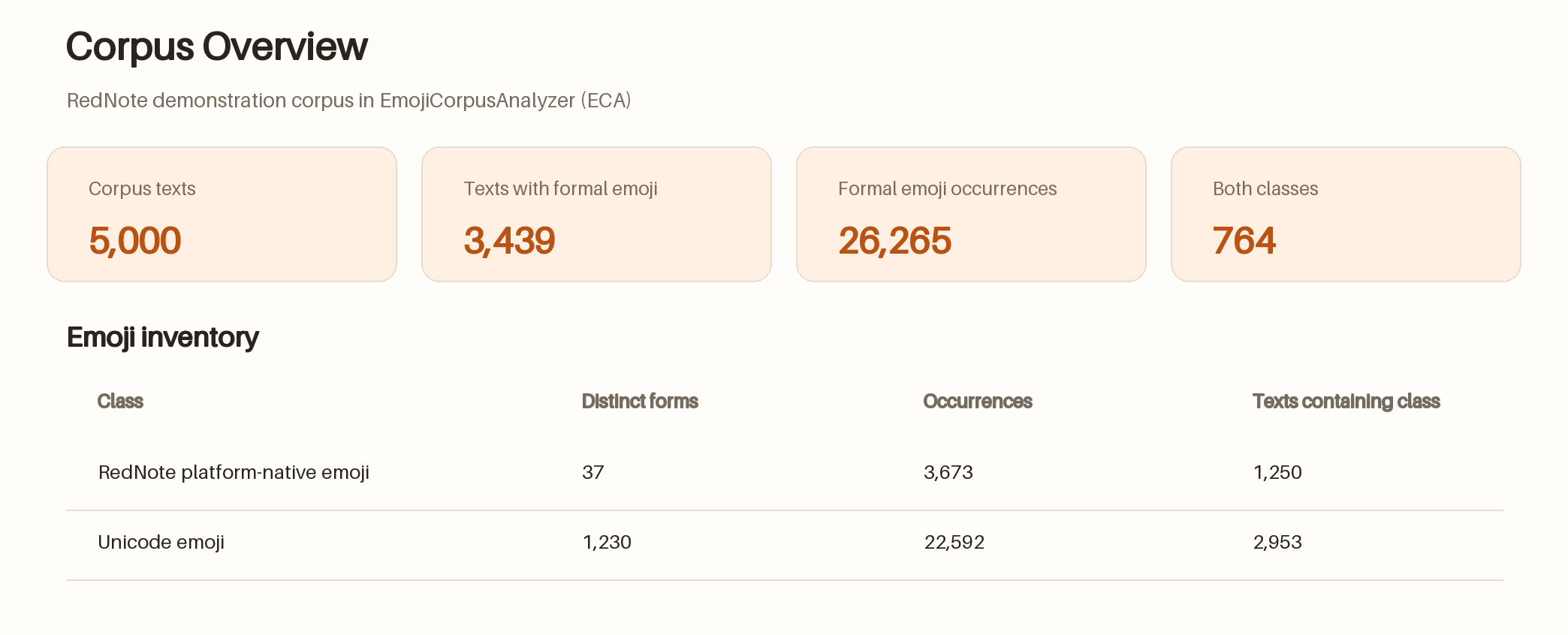}
  \caption{Aggregate overview generated from the RedNote demonstration index}
  \label{fig:overview}
\end{figure}

Figure~\ref{fig:overview} summarizes the class counts calculated
from the RedNote index. Table~\ref{tab:inventory} gives the inventory,
occurrence count, and text coverage for each class in both
\CorpusScope{}-text corpora. A text contributes to class coverage
once if it contains any formal emoji of that class. In RedNote,
1,250 texts contain platform-native emoji, 2,953 contain Unicode
emoji, and 764 contain both. The union consists of
\CorpusEmojiTexts{} texts.

\begin{table}[!htbp]
  \centering
  \small
  \caption{Formal emoji inventories and text coverage by corpus and class}
  \label{tab:inventory}
  \begin{tabular}{llrrrr}
    \toprule
    Corpus & Class & Occurrences & Texts with class & Text coverage (\%) & Distinct forms \\
    \midrule
    \InventoryRows
    \bottomrule
  \end{tabular}
\end{table}

The composition of the two corpora differs even with the total
number of formal emoji occurrences fixed by pairing. Platform-native
emoji account for 17,577 occurrences, or 66.9\%, in the Weibo corpus.
Unicode emoji account for 22,592 occurrences, or 86.0\%, in the
RedNote corpus.

\subsection{Operational placement}

ECA divides each text into operational sentence units at selected
punctuation marks and line breaks. For an indexed occurrence, the
structural view checks for lexical material on each side within the
same unit. The check for lexical material omits formal emoji, topic spans,
URLs, and masked mentions. Code points in \Code{U+3400}--\Code{U+9FFF}
and ASCII letters and digits count as lexical material.
An occurrence is \emph{initial} when lexical material is present
only to its right, \emph{final} when present only to its left,
\emph{medial} when present on both sides, and \emph{standalone}
when absent on both sides. Punctuation adjacency is recorded
separately.

\begin{figure}[!htbp]
  \centering
  \includegraphics[width=\linewidth]{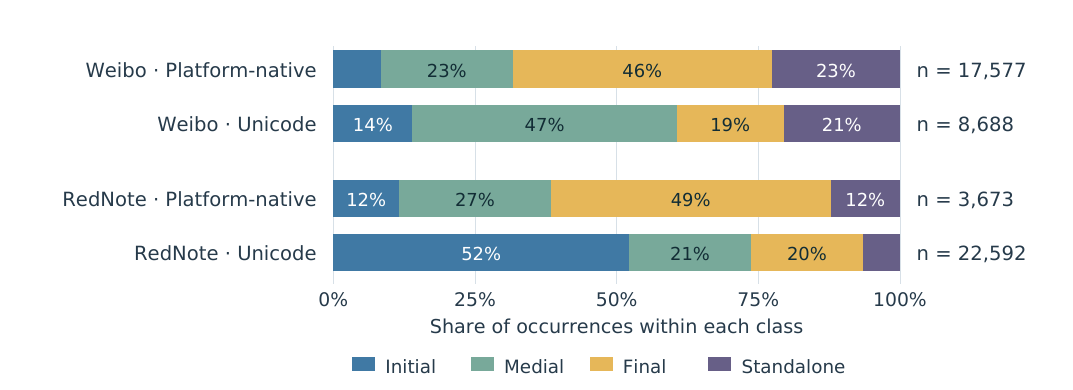}
  \caption{Operational sentence positions by corpus and emoji class
    (\(n\) = occurrences, percentages rounded within each corpus and class)}
  \label{fig:positions}
\end{figure}

Final is the largest position category for platform-native emoji in
both corpora, accounting for 45.7\% of those occurrences in Weibo
and 49.4\% in RedNote (Figure~\ref{fig:positions}). For Unicode emoji,
the most frequent positions are medial in Weibo (46.7\%) and initial
in RedNote (52.2\%). Each percentage uses the number of occurrences
in that corpus and class as its denominator.

\subsection{Exact-form retrieval and context verification}

Among exact Unicode sequences in both corpora, we select the form
that maximizes the smaller of the two full-scope matching-text counts,
\(\min(T_{\mathrm{Weibo}}(e), T_{\mathrm{RedNote}}(e))\). We break
ties by the smaller occurrence count and then by code-point order.
The selected form is \Code{\ProbeCode} (SPARKLES, \SparklesGlyph{}).

\begin{table}[!htbp]
  \centering
  \small
  \caption{Exact-form retrieval and collocation for
    \Code{\ProbeCode} (\SparklesGlyph{})}
  \label{tab:walkthrough}
  \begin{tabular}{lrrrrrr}
    \toprule
    Corpus & Scope texts & Occurrences & Matching texts & Anchors & Left events & Right events \\
    \midrule
    \WalkthroughRows
    \bottomrule
  \end{tabular}
  \par\smallskip
  \begin{minipage}{0.94\linewidth}
    \footnotesize
    In each corpus, set \UI{Text roles} to \UI{Original post}.
    In \UI{Concordance}, set \UI{Emoji class} to \UI{Any} and
    select \SparklesGlyph{} under \UI{Emoji forms}, with other
    search constraints cleared. In \UI{Collocation}, use the
    \UI{Unicode emoji} target class, \UI{Word} analysis,
    \UI{Window counts}, and five token positions on each side.
  \end{minipage}
\end{table}

\subsubsection*{Frequency and concordance}

In \UI{Emoji Frequency}, locate the glyph in the \UI{Unicode emoji}
tab with the same text roles as in Table~\ref{tab:walkthrough}.
Its \UI{Occurrences} and \UI{Texts with form} columns report
\(F(e,S)\) and \(T(e,S)\), respectively. The \UI{Any} setting in
the concordance query keeps texts containing both emoji classes
eligible. The resulting \UI{Matching texts} totals agree with
\UI{Texts with form} for both corpora.

\subsubsection*{Lexical windows at verified anchors}

For \UI{Collocation}, select the same glyph as the target with the
settings in Table~\ref{tab:walkthrough}. We use \Code{jieba}
0.42.1 \citep{jiebaSoftware} with an empty user dictionary and
research lexicon selection. Turn off \UI{Include topic text},
\UI{Use stopword list}, and \UI{Include emoji as collocates}, and
set \UI{Minimum co-occurrences} to 1.

A neighbouring token contributes a window event if it is eligible
under these settings and falls within five positions on the
specified side of the anchor in the same operational sentence unit.
Filtering retains the original token positions when defining the
window. Every anchor in Table~\ref{tab:walkthrough} retains the
exact indexed span of its occurrence. The sum of the \UI{Left count}
or \UI{Right count} column in the CSV export gives the
corresponding directional event total.

\section{Verification and scope}

The verification script uses ECA parser version \Code{eca-emoji-parser-2}.
It checks the SHA-256 checksums of the JSONL files and their profiles,
rebuilds both indexes, checks every indexed
span against its text slice, and verifies the paired formal emoji
counts record by record. For \Code{\ProbeCode}, it compares the
frequency and concordance matching-text counts and verifies the
collocation anchors against the indexed occurrences. These checks
establish internal agreement on the two demonstration corpora under
the specified retrieval settings.

The pairing fixes the total number of formal emoji occurrences per
text. The class and position distributions describe these corpora
under their profiles and boundary rules. Platform-level comparisons
would require a separate sampling frame and comparable discourse
units. Recognition accuracy, ranked retrieval relevance, and runtime
performance call for separate evaluations using independent
annotations, relevance judgments, and timing measurements,
respectively.

\Needspace{7\baselineskip}
\section{Next steps}

Chinese word segmentation depends on domain and annotation
conventions \citep{emerson2005,zhangMicroblog2012}. A follow-up
evaluation can compare \Code{jieba} and a specified \Code{spaCy}
Chinese configuration against manually annotated word and emoji
boundaries \citep{spacyChinese,luo2019}. The annotated spans would
also make it possible to test how segmentation affects collocate
counts and rankings. Extending the demonstration to records with
reply links would support closer analysis of emoji in multi-turn
exchanges. Claims about syntactic attachment, prosodic phrasing,
and discourse function require evidence suited to each analysis.

\section{Conclusion}

\Software{EmojiCorpusAnalyzer} (ECA) links Unicode and platform-native
emoji to their exact spans in normalized social-media texts. The
stand-off index lets researchers move from occurrence counts to
matching texts and lexical context. In the two count-matched
demonstration corpora, the walkthrough on \Code{\ProbeCode}
(\SparklesGlyph{}) recovers the same matching-text counts across
frequency and concordance, and the collocation anchors preserve the
indexed spans. The documented settings make those results
reproducible on the same inputs.

\section*{Resource Availability}

The ECA software, paired demonstration corpora, and verification
scripts are maintained in the authors' local project package. The
two demonstration datasets in the package dated 3 December 2026 each
contain \CorpusScope{} normalized JSONL records. The package also includes the platform profiles,
SHA-256 manifest, and documentation of the cleaning and masking
procedure. Readers may contact the corresponding author to inquire
about access to the software and demonstration datasets. These
materials are intended for noncommercial research, teaching, and
methodological demonstration.

\section*{AI assistance}

\Software{OpenAI Codex} assisted with the software implementation of ECA and with the preparation and verification of the companion reproduction scripts.

\clearpage
\bibliographystyle{plainnat}
\begingroup
\small
\setlength{\bibsep}{1pt}
\bibliography{references}
\endgroup
\end{document}